\documentclass[aps,prl,twocolumn,10pt,superscriptaddress,nofootinbib]{revtex4-2}
\usepackage{amssymb}
\usepackage{amsmath}
\usepackage{amstext}
\usepackage{bm}
\usepackage{latexsym}
\usepackage{graphicx}
\usepackage{color}
\usepackage[dvipsnames]{xcolor}
\usepackage[colorlinks=true,citecolor=Blue,linkcolor=RubineRed,urlcolor=Blue]{hyperref}

\begin{document}

\title{Anomalous Coarsening Driven by Spin-Liquid Memory in Kagome Spin Ice}

\author{Zhijie Fan}
\email{zfanac@ustc.edu.cn}
\affiliation{Shanghai Research Center for Quantum Science and CAS Center for Excellence in Quantum Information and Quantum Physics, University of Science and Technology of China, Shanghai 201315, China}
\affiliation{Hefei National Laboratory, University of Science and Technology of China, Hefei 230088, China}

\author{Gia-Wei Chern}
\email{gc6u@virginia.edu}
\affiliation{Department of Physics, University of Virginia, Charlottesville, VA 22904, USA}

\begin{abstract}
In the charge-ordered phase of Kagome spin ice, staggered magnetic-charge order coexists with a critical spin liquid. We show that the dynamical coupling between these fragmented sectors produces anomalous coarsening even when the energy depends solely on the charges. Following a quench to zero temperature, single-spin-flip Glauber Monte Carlo simulations yield domain growth $\ell(t)\sim t^\alpha$ with $\alpha=0.418(2)$, below the Allen-Cahn value $1/2$, while dynamic scaling and Porod's law continue to hold. Projecting the microscopic dynamics onto the charges reveals non-Markovian memory generated by spin rearrangements along moving interfaces. With the domain interiors frozen, extended loops and strings in the critical spin background allow this memory to span the growing domains. Relaxing the background through charge-preserving hexagonal loop updates restores growth close to the Allen-Cahn law, consistent with a Markovian model that evolves the charges directly. Charge persistence shows a corresponding change in its temporal exponent, while the persistence curves nearly collapse when expressed in terms of $\ell(t)$. Spin-liquid memory thus renormalizes the coarsening clock while preserving the spatial structure of two-dimensional Ising coarsening.
\end{abstract}

\maketitle

\textit{Introduction.---}
Geometrical frustration arises when local interactions cannot be satisfied simultaneously, often producing extensive degeneracy and emergent collective phenomena~\cite{ramirez1994,moessner2006,balents2010,lacroix2011}. In spin ice, such local constraints can induce spin fragmentation, in which the spin field separates into coexisting ordered and disordered components~\cite{canals2016,lhotel2020}. On the Kagome lattice, frustrated nearest-neighbor (NN) interactions select a macroscopically degenerate ice manifold in which each triangle obeys the \textit{two-in--one-out} or \textit{one-in--two-out} ice rule, giving rise to a classical spin liquid~\cite{wolf1988,chern2011,chern2012,castelnovo_magnetic_2008}. A \textit{charge-ordered} (spin ice II) phase emerges when this degeneracy is partially lifted by long-range dipolar interactions~\cite{chern2011} or by a NN repulsion between emergent magnetic charges~\cite{chern2012,mizoguchi2017}. In this phase, the magnetic charges on the triangles develop staggered long-range order, while the divergence-free component of the spin field remains disordered. This disordered spin sector maps onto close-packed dimer coverings of the honeycomb lattice and forms a critical spin liquid with a residual entropy of approximately $0.108\,k_{\mathrm B}$ per spin~\cite{udagawa2002,moessner2003,chern2011}. Signatures of spin fragmentation have been observed in artificial Kagome spin-ice arrays~\cite{canals2016,shen2022,yue2022,ge2023} and in bulk compounds~\cite{paddison2016,dun2020}.

The equilibrium properties of this fragmented, charge-ordered phase are well established~\cite{moessner2003,chern2011,chern2012,canals2016,lhotel2020}, and at first sight its phase-ordering kinetics after a quench~\cite{bray1994a,puri} appear governed by the charge sector alone. The charge-ordering transition breaks a discrete $\mathbb{Z}_2$ symmetry and belongs to the two-dimensional (2D) Ising universality class~\cite{chern2011,mizoguchi2017}. Moreover, the interaction energy in this regime can generally be written in a charge-only form, as in the dumbbell description of spin ice~\cite{castelnovo_magnetic_2008,chern2011,chern2012}, while the charge-ordered ice manifold retains an extensively degenerate, divergence-free spin sector. For the nonconserved staggered charge order parameter, Model~A~\cite{hohenberg1977} therefore predicts curvature-driven domain growth according to the Allen-Cahn law, $\ell(t)\sim t^{1/2}$~\cite{allen1979,bray1994a,bray1994,lai1988}. Microscopically, however, the two channels remain coupled because the charges evolve through flips of the spins shared by neighboring triangles. Two spin configurations with identical charges can allow different domain-wall moves. Whether the emergent charge-ordering process still obeys Model~A kinetics when coupled dynamically to a critical spin-liquid background thus remains an open question.

In this Letter, we show that coupling to the critical spin-liquid background drives subdiffusive coarsening of the emergent charge order in Kagome spin ice. Using zero-temperature Glauber dynamics in a minimal short-range model, we find that dynamic scaling and Porod's law still hold, while the characteristic charge domain size grows as $\ell(t) \sim t^{\alpha}$ with $\alpha = 0.418(2) < 1/2$. Eliminating the spins from the microscopic master equation~\cite{zwanzig1961} shows that the projected charge dynamics are non-Markovian and acquire a history-dependent memory kernel from hidden spin rearrangements. At zero temperature, the bulk spin background is frozen and dimer rearrangements occur only along moving one-dimensional (1D) interfaces. Because each growing domain interior forms a 2D critical dimer liquid with extended spin loops and strings spanning up to $\ell(t)$, these boundary-driven rearrangements generate a scale-dependent memory that slows coarsening beyond a constant prefactor. Relaxing the spin-liquid background via charge-preserving hexagonal loop updates, or evolving charges directly in a spin-free Markovian honeycomb model, suppresses this memory and recovers growth close to the Allen-Cahn law. Finally, the charge persistence probability $P(t) \sim t^{-\theta}$~\cite{bray2013} shows a parallel suppression ($\theta \approx 0.186$) and recovery ($\theta \approx 0.230$). In contrast, the inferred persistent-site fractal dimension $d_f = d - \theta/\alpha$ changes little~\cite{manoj_scaling_2000,blanchard2014,christiansen2021}. These results indicate that the critical spin-liquid background renormalizes the coarsening clock while preserving the spatial structure of 2D Ising coarsening.

\textit{Model and method.---}
We consider a minimal short-range model on the Kagome lattice that stabilizes staggered magnetic-charge order~\cite{chern2011,chern2012,mizoguchi2017},
\begin{align}\label{eq:spin_charge_hamiltonian}
    \mathcal{H} = J \sum_{\langle i,j\rangle}\sigma_i \sigma_j + K \sum_{\langle \alpha,\beta \rangle} Q_{\alpha} Q_{\beta},
\end{align}
where $\sigma_i = \pm 1$ denotes the local easy-axis Ising spin at Kagome site $i$, $\langle i,j\rangle$ runs over NN Kagome bonds, and $\langle \alpha,\beta\rangle$ connects adjacent triangles on the dual honeycomb lattice. Each triangle $\alpha$ carries magnetic charge $Q_\alpha = \eta_\alpha \sum_{i \in \alpha}\sigma_i \in \{\pm 1, \pm 3\}$, with $\eta_\alpha = \pm 1$ on up and down triangles, respectively. Here $J > 0$ is the NN antiferromagnetic spin-ice coupling, and $K > 0$ is a NN charge repulsion capturing the leading short-range part of the magnetic Coulomb interaction. Expanding $Q_\alpha Q_\beta$ in terms of $\sigma_i$ equivalently maps $\mathcal{H}$ onto a short-range Ising model with equal second- and inter-triangle third-neighbor couplings, as detailed in the Supplemental Material~\cite{suppl,mizoguchi2017}. Since $\sum_{\langle i,j\rangle}\sigma_i\sigma_j = \frac{1}{2}\sum_\alpha (Q_\alpha^2 - 3)$, $\mathcal{H}$ depends solely on the charge configuration. For $0 < K < J/3$, the dominant coupling $J$ suppresses $|Q_\alpha| = 3$ defects and enforces the $|Q_\alpha| = 1$ ice rule, while $K > 0$ favors alternating charges $Q_\alpha = -Q_\beta$ on adjacent triangles and drives a 2D Ising transition into a staggered charge-ordered phase with macroscopic ground-state spin degeneracy. Within the ice manifold at $T = 0$, single-spin Glauber transition probabilities depend only on the signs of local energy changes and remain strictly independent of $K/J$ throughout $0 < K < J/3$~\cite{suppl}.

To investigate the coarsening dynamics, we initialize the system in random spin configurations ($T = \infty$) and quench it to $T = 0$ using single-spin-flip Glauber Monte Carlo (MC) dynamics~\cite{glauber_time-dependent_1963}. At each step, a randomly selected spin is flipped with probability $1$ if $\Delta E < 0$, $1/2$ if $\Delta E = 0$, and $0$ if $\Delta E > 0$. Time $t$ is measured in MC sweeps, with one sweep comprising $N_s = 3L^2$ single-spin update attempts on a lattice of linear size $L$. We simulate $L = 64, 128, 256$, and $512$ up to $t = 10^4$, averaging over at least $500$ independent trajectories per system size. Domain growth is quantified via the equal-time connected correlation function $C(\bm{r},t) = \langle W(\bm{r}_0,t) W(\bm{r}_0+\bm{r},t) \rangle - \langle W(\bm{r}_0,t) \rangle \langle W(\bm{r}_0+\bm{r},t) \rangle$ of the local staggered order parameter $W_\alpha = \eta_\alpha Q_\alpha$, evaluated along the principal lattice axes as $C(r,t)$ together with the structure factor $S(k,t)$~\cite{suppl}. The characteristic domain size $\ell(t)$ is extracted from $C(\ell(t), t) = C_0$ with $C_0 = 0.3$~\cite{humayun1991,suppl}.

\begin{figure}[t]
    \centering
    \includegraphics[width=\linewidth]{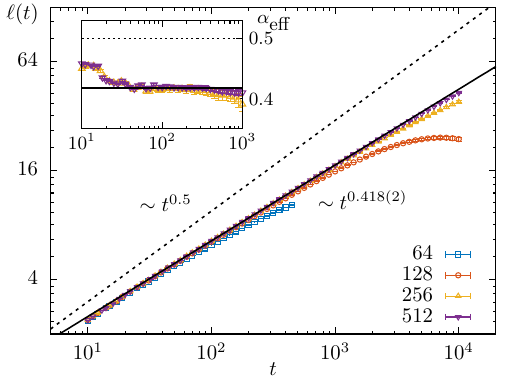}
    \caption{Time evolution of the characteristic domain size $\ell(t)$ in the charge-ordered phase following a quench from $T = \infty$ to $T = 0$ for system sizes $L = 64, 128, 256$, and $512$. For $t > 10$, $\ell(t)$ follows a power-law growth $\ell(t) \sim t^{\alpha}$ with $\alpha = 0.418(2)$ (solid line, fitted for $L = 512$ over $10^2 \le t \le 1.5 \times 10^3$), slower than the conventional Allen-Cahn scaling $\alpha = 0.5$ for Model~A (dashed line). Inset: time-dependent effective exponent $\alpha_{\text{eff}}(t) = d\ln\ell(t)/d\ln t$ for $L = 256$ and $512$, evaluated over quarter-decade intervals, showing a flat plateau around $0.418$ beyond the early-time transient.}
    \label{fig:characteristic_length}
\end{figure}

\textit{Growth law of charge-ordered domains.---}
From symmetry and conservation laws alone, the staggered charge order breaks a discrete $\mathbb{Z}_2$ sublattice symmetry and is described by a nonconserved scalar order parameter. In standard Model~A kinetics, curvature-driven coarsening obeys the Allen-Cahn growth law $\ell(t) \sim t^{\alpha}$ with $\alpha = 1/2$ for all subcritical quenches~\cite{allen1979,bray1994a,bray1994,christiansen2021}. In contrast, as shown in Fig.~\ref{fig:characteristic_length}, our zero-temperature simulations of Kagome spin ice reveal a slower power-law growth for $t > 10$ with a fitted exponent $\alpha = 0.418(2)$. Curves for $L = 64$ to $512$ overlap prior to late-time finite-size saturation, confirming that this reduced exponent is not a finite-size artifact. To check for finite-time drift, we evaluate the effective exponent $\alpha_{\text{eff}}(t) = d\ln\ell(t)/d\ln t$ via finite differences over quarter-decade intervals~\cite{cheon2011}. As shown in the inset of Fig.~\ref{fig:characteristic_length}, after an early-time transient, $\alpha_{\text{eff}}(t)$ remains flat around $0.418$ over more than a decade in time, establishing a robust subdiffusive coarsening regime.

\begin{figure}[t]
    \centering
    \includegraphics[width=0.9\linewidth]{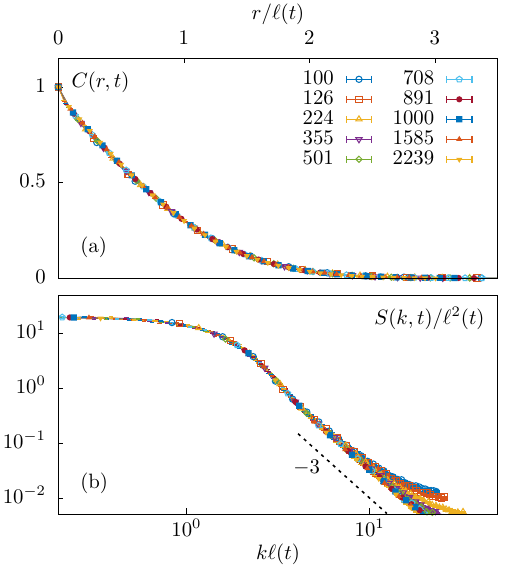}
\caption{Dynamic scaling of the charge-ordered domains at $T = 0$ for $L = 512$ at the times $t$ listed in the legend. (a) Rescaled equal-time charge correlation function $C(r,t)$ versus $r/\ell(t)$. (b) Log-log plot of the rescaled structure factor $S(k,t)/\ell^2(t)$ versus $k\ell(t)$. The dashed line indicates the $k^{-3}$ decay expected from Porod's law in two dimensions. In both panels, data across different times collapse onto a single master curve using $\ell(t) \sim t^{0.418}$.}
    \label{fig:dynamic_scaling_function}
\end{figure}

To characterize the evolving domain morphology, we test the dynamic scaling hypothesis~\cite{bray1994a,puri,rutenberg1995}, under which late-stage coarsening is statistically self-similar in time and governed by a single length scale $\ell(t)$:
\begin{align}\label{eq:dynamic_scaling}
    C(r,t) = \tilde{C}\left(r/\ell(t)\right), \qquad
    S(k,t) = \ell^2(t) \tilde{S}\left(k\ell(t)\right),
\end{align}
with time-independent scaling functions $\tilde{C}$ and $\tilde{S}$. Using $\ell(t) \sim t^{0.418}$, both $C(r,t)$ and $S(k,t)/\ell^2(t)$ across different times collapse onto single master curves (Fig.~\ref{fig:dynamic_scaling_function})~\cite{humayun1991,kim2003,christiansen2021}, confirming single-length scaling of the charge correlations across the subdiffusive regime. Furthermore, at large scaled wavevectors $k\ell(t) \gg 1$, the rescaled structure factor shows a $k^{-3}$ tail [Fig.~\ref{fig:dynamic_scaling_function}(b)], consistent with 2D Porod's law for sharp 1D domain interfaces~\cite{bray1994a,puri}.

\begin{figure}[t]
    \centering
    \includegraphics[width=0.9\linewidth]{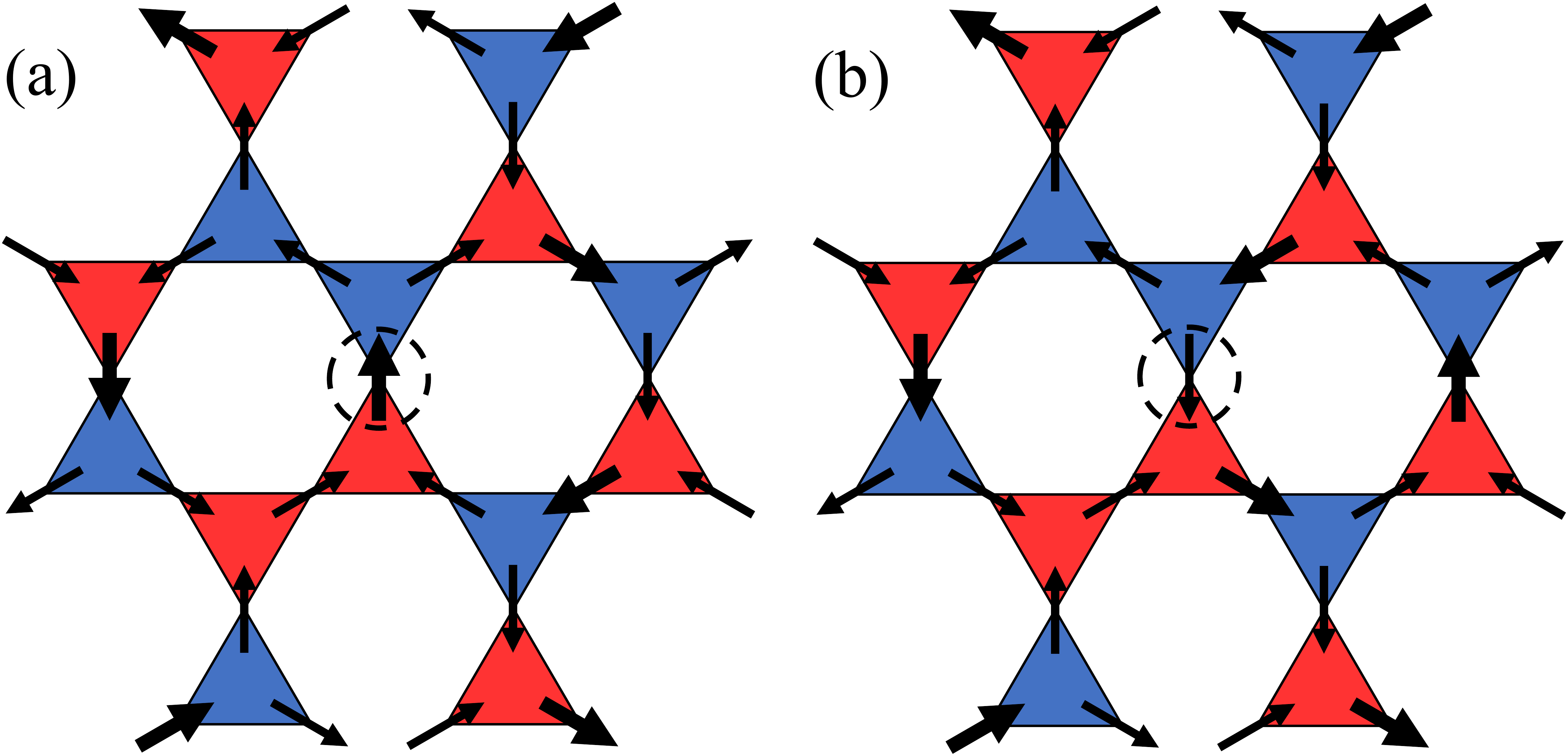}
    \includegraphics[width=0.9\linewidth]{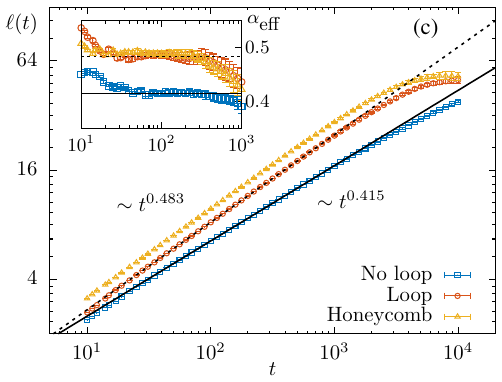}
\caption{Constrained domain-wall motion and its relaxation via loop updates. (a) Charge domain wall between two staggered domains (red and blue triangles: $Q_\alpha = +1$ and $-1$; thick and thin arrows: minority dimers and majority spins). The central boundary spin (dashed circle) is a dimer and cannot flip at $T = 0$ without violating the ice rule. (b) Flipping six alternating spins around the right hexagon preserves all charges and converts the central spin into an unblocked majority spin. (c) Domain size $\ell(t)$ versus $t$ at $T = 0$ ($L = 256$) without (``No loop'', solid fit $\sim t^{0.415}$) and with (``Loop'', dashed fit $\sim t^{0.483}$) hexagonal loop updates, compared with the charge-only honeycomb Kawasaki model (``Honeycomb''). Inset: effective exponents $\alpha_{\text{eff}}(t)$ with solid ($0.415$) and dashed ($0.483$) reference lines.}
    \label{fig:growth_law_with_loop_update}
\end{figure}

\textit{Constrained domain-wall motion.---}
The anomalous coarsening originates from kinetic constraints on domain-wall motion imposed by the underlying spin configurations. During coarsening, certain local spin arrangements prohibit interface displacements that would otherwise be energetically favorable in the charge sector. As illustrated in Fig.~\ref{fig:growth_law_with_loop_update}(a), this blocking is clear in the dimer representation, where each minority spin shared by two triangles forms a dimer (thick arrow) on the dual honeycomb lattice. Across a charge domain wall, two adjacent triangles carry charges of the same sign, so the spin shared between them cannot flip without creating a $|Q_\alpha| = 3$ defect and is frozen at $T = 0$. Domain-wall propagation must therefore proceed by flipping an adjacent spin connecting opposite charges along the boundary. If that boundary spin already forms a dimer, serving as the common minority spin of the two triangles it connects, flipping it violates the ice rule and creates costly $|Q_\alpha| = 3$ defects, which is forbidden at $T = 0$ [Fig.~\ref{fig:growth_law_with_loop_update}(a)]. Consequently, the local spin configuration dynamically pins the domain wall. Unlike coarsening with domain-size-dependent energy barriers, which freezes completely at $T = 0$~\cite{shore_logarithmically_1992,rao_slow_1995,paul2005}, here interface motion remains barrierless along unblocked channels. Yet if blocking sites were distributed uniformly and independently along the boundary, they would merely reduce the constant kinetic prefactor without altering $\alpha = 1/2$~\cite{bray1994a}.

In Kagome spin ice, these blocking events are not independent because a moving interface rearranges the local spin configuration and changes which boundary spins can flip next. Within the ice manifold, exponentially many spin configurations share the same charges and domain-wall energy, yet expose different unblocked boundary spins. Projecting the microscopic master equation onto the charge sector~\cite{zwanzig1961} therefore yields non-Markovian dynamics with a history-dependent memory kernel. Moreover, the interior of an ordered domain is frozen at $T = 0$: flipping a majority spin costs $\Delta E = 8K > 0$, and flipping a minority spin violates the ice rule. Dimer coverings thus rearrange only along moving domain walls, redistributing blocked boundary spins and generating local memory. Even for a single hexagon embedded in an ordered background, this projection gives an exact memory kernel whose decay time is shortened by hexagonal loop flips. See Supplemental Material~\cite{suppl} for details.

We propose that the critical dimer structure of the ordered domains extends this interfacial memory to the coarsening scale $\ell(t)$. Inside a defect-free domain, minority spins define a honeycomb dimer covering, while spin configurations with identical charges differ along closed cycles of alternating spins whose reversal reconnects the complementary network of majority-spin loops and boundary-terminated strings~\cite{suppl}. In a 2D critical honeycomb dimer liquid~\cite{moessner2003,kenyon2008,henley2010}, these loops and strings span length scales up to $\ell(t)$~\cite{kondev1996,jaubert2011}. At $T = 0$, structures of span $R \lesssim \ell(t)$ can reorganize only from the moving 1D boundary, so their relaxation times grow with $R$~\cite{rakala2021,husterzapke2025}.

Phenomenologically, because the ice-manifold energy depends only on domain-wall length, interfaces remain driven by curvature with line stiffness $\gamma$. In standard Allen-Cahn kinetics with constant friction $\zeta_0$, curvature driving yields $\ell^2(t) \sim (\gamma/\zeta_0)t$. Coupling the interface to slow spin-background modes adds a history-dependent drag, replacing $\zeta_0$ with a memory-dressed effective friction~\cite{suppl},
\begin{align}\label{eq:memory_allen_cahn}
    \ell^2(t) \sim \frac{\gamma t}{\zeta_0 + \tilde{\Gamma}\!\left(\ell^{-1}(t), t^{-1}\right)},
\end{align}
where $\tilde{\Gamma}(\ell^{-1}(t), t^{-1})$ captures the coarse-grained memory friction at length scale $\ell(t)$ and rate $t^{-1}$. Equation~\eqref{eq:memory_allen_cahn} alone does not determine the scaling of $\tilde{\Gamma}$: local modes with bounded lifetimes yield a finite $\tilde{\Gamma}(0,0)$ and preserve $\alpha = 1/2$. Instead, when extended loops and strings in the critical dimer covering remain coupled to the interface with relaxation times growing with $\ell(t)$, $\tilde{\Gamma}(\ell^{-1}(t), t^{-1})$ diverges algebraically and slows coarsening to $\ell(t) \sim t^\alpha$ with $\alpha < 1/2$~\cite{suppl}. If these dimer-covering structures underlie the growing friction, reconfiguring them in the bulk while keeping the charge configuration unchanged should suppress this long-time memory and restore growth toward the Allen-Cahn law.

\begin{figure}[t]
    \centering
    \includegraphics[width=\linewidth]{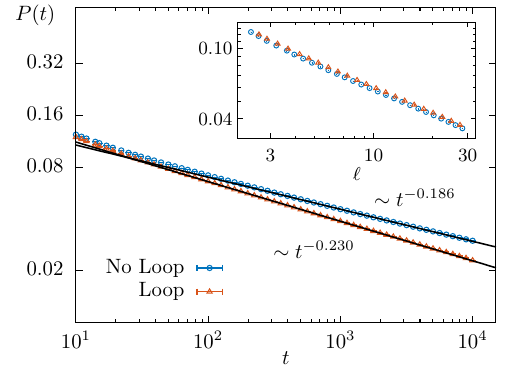}
\caption{Power-law decay of the magnetic-charge persistence probability, $P(t) \sim t^{-\theta}$, at $T = 0$ for $L = 256$. Under pure single-spin Glauber dynamics, labeled ``No Loop'', the persistence exponent is suppressed to $\theta \approx 0.186$, reflecting prolonged configurational memory of the initial state. Incorporating hexagonal loop updates, labeled ``Loop'', increases the exponent to $\theta \approx 0.230$, comparable to standard 2D Ising coarsening over similar time windows. Inset: parametric plot of the same $P(t)$ against the simultaneously measured domain size $\ell(t)$ from Fig.~\ref{fig:growth_law_with_loop_update}(c), showing that the two datasets nearly collapse onto a single curve without rescaling.}
    \label{fig:persistence}
\end{figure}

We test this prediction directly by introducing charge-preserving hexagonal loop updates~\cite{chern2011,chern2012,hallen2022}: attempting $O(L^2)$ random six-spin flips of alternating hexagons per MC sweep rearranges the dimer covering inside the bulk without changing any charges or costing energy [Fig.~\ref{fig:growth_law_with_loop_update}(b)]. As shown in Fig.~\ref{fig:growth_law_with_loop_update}(c), loop updates accelerate domain growth to $\ell(t) \sim t^{0.483}$ (dashed line), close to the Allen-Cahn exponent $\alpha = 1/2$. As an independent benchmark, we simulate a spin-free Markovian reference model of antiferromagnetic Ising charges on the honeycomb lattice under zero-temperature nearest-neighbor Kawasaki exchange~\cite{fogedby1988,das2017}, which assigns transition rates directly to charges without spin constraints~\cite{suppl}. For $L = 256$, the loop-updated and honeycomb reference curves differ mainly by a constant prefactor and have overlapping $\alpha_{\text{eff}}(t)$ near $0.483$ (inset), indicating that local loop updates suppress the interface-coupled spin memory that slows coarsening under pure Glauber dynamics.

We further probe this memory via the persistence probability $P(t)$, the fraction of triangles whose magnetic charge has remained unchanged up to time $t$~\cite{bray2013}. In coarsening systems, $P(t) \sim t^{-\theta}$, where $\theta$ relates to the fractal dimension $d_f$ of persistent sites via $d_f = d - \theta/\alpha$~\cite{manoj_scaling_2000}. For 2D Ising coarsening under single-spin Glauber dynamics, finite-time fits over $t \lesssim 10^4$ give $\theta \approx 0.22\text{--}0.225$ and extrapolate asymptotically to $\theta = 0.199(2)$, corresponding to $d_f \approx 1.55\text{--}1.60$~\cite{blanchard2014,christiansen2021}. As shown in Fig.~\ref{fig:persistence}, pure Glauber dynamics in Kagome spin ice yield a suppressed exponent $\theta \approx 0.186$, reflecting slower interface sweeping due to spin-liquid memory, whereas loop updates increase the exponent to $\theta \approx 0.230$. To eliminate the coarsening clock without assuming a specific growth-law form, we plot $P(t)$ directly against the simultaneously measured domain size $\ell(t)$ in the inset of Fig.~\ref{fig:persistence}. Both datasets nearly collapse without rescaling onto a common power law $P \sim \ell^{-(d-d_f)}$. The inferred persistent-site fractal dimensions, $d_f \approx 1.55$ for pure Glauber dynamics and $1.52$ with loop updates, remain close to estimates for 2D Ising coarsening~\cite{blanchard2014,christiansen2021}, confirming that spin-liquid memory renormalizes the coarsening clock while preserving the 2D Ising domain geometry.

\textit{Discussion and conclusion.---}
In summary, zero-temperature coarsening of the fragmented charge-ordered phase in Kagome spin ice is anomalously slow, $\ell(t) \sim t^{\alpha}$ with $\alpha = 0.418(2) < 1/2$, owing to non-Markovian kinetic constraints imposed on moving domain walls by the underlying critical spin liquid. Both charge-preserving hexagonal loop updates that relax the spin background and a spin-free Markovian honeycomb charge model recover growth close to standard Model~A scaling.

Our results extend constraint-driven, non-Markovian kinetics in frustrated lattices from single-defect transport~\cite{chakraborty2026,pei2026} to collective symmetry-breaking phase ordering. In 2D square ice and dimer models, an isolated zero-dimensional defect diffusing in a constrained background shows trail-induced subdiffusion that crosses over to normal diffusion at finite defect density~\cite{chakraborty2026}, while in three dimensions background memory gives rise to hydrodynamic long-time tails~\cite{pei2026}. Here, non-Markovian spin-liquid memory directly governs macroscopic domain coarsening: curvature-driven 1D interfaces bound growing defect-free 2D spin-liquid domains whose memory cutoff expands with $\ell(t)$. This physics also differs fundamentally from zero-temperature coarsening in the triangular-lattice Ising antiferromagnet, which has a comparable effective exponent ($\alpha \approx 0.43$)~\cite{kim2003,karsai2009} but lacks long-range order at $T = 0$ and relaxes via point-like vortex annihilation with $\ell(t) \sim (t/\ln t)^{1/2}$~\cite{yurke1993,bray2000,karsai2009}. In Kagome spin ice, genuine $\mathbb{Z}_2$ charge order with sharp 1D interfaces coexists with a critical dimer background dual to a rough height field with logarithmic correlations~\cite{kenyon2008,henley2010,henley1997}, and the resulting nonlocal memory friction naturally yields subdiffusive power-law coarsening $\ell(t) \sim t^\alpha$~\cite{suppl}.

Finally, because domain-wall blocking stems from the local ice rule controlled by $J$, this subdiffusive coarsening persists across low temperatures below $T_c$, where thermally activated background rearrangements remain rare over the observation window~\cite{suppl}. Consequently, such history-dependent interface kinetics can be probed by real-space imaging in artificial Kagome spin-ice arrays~\cite{canals2016,shen2022,yue2022,ge2023} or through temporally correlated magnetic noise in bulk SQUID measurements~\cite{dusad_magnetic_2019,hallen2022,samarakoon2022}.

\begin{acknowledgments}
Z.~F. acknowledges support from the National Natural Science Foundation of China (NSFC) under Grant No.~12504265, as well as the Quantum Science and Technology-\allowbreak National Science and Technology Major Project (under Grant No.~2021ZD0301900). G.~W.~C. was partially supported by the U.S. Department of Energy, Office of Science, Basic Energy Sciences, through DE-SC0026087.
\end{acknowledgments}

\bibliography{spin_ice_coarsening_dynamics}

\end{document}

\title{Supplemental Material for ``Anomalous Coarsening Driven by Spin-Liquid Memory in Kagome Spin Ice''}

\author{Zhijie Fan}
\affiliation{Shanghai Research Center for Quantum Science and CAS Center for Excellence in Quantum Information and Quantum Physics, University of Science and Technology of China, Shanghai 201315, China}
\affiliation{Hefei National Laboratory, University of Science and Technology of China, Hefei 230088, China}

\author{Gia-Wei Chern}
\affiliation{Department of Physics, University of Virginia, Charlottesville, VA 22904, USA}

\maketitle

\section{Spin-Charge Hamiltonian}

\begin{figure}[b]
    \centering
    \includegraphics[width=0.95\linewidth]{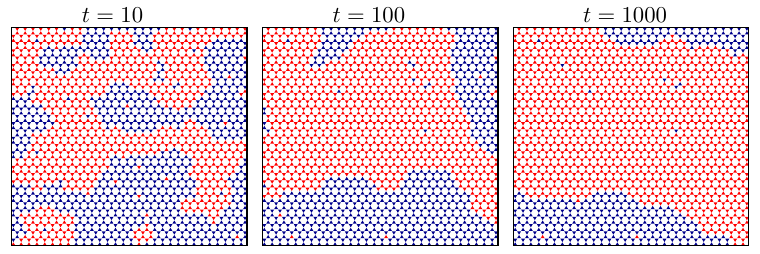}
    \caption{Snapshots of domain coarsening in the charge-ordered phase at $T=0$ obtained from single-spin Glauber dynamics simulations. The staggered charge order parameter on triangle $\alpha$ is defined as $W_\alpha = \eta_\alpha Q_\alpha$, with $\eta_\alpha = +1$ ($-1$) on up (down) triangles so that the two symmetry-broken ground states correspond to uniform $W_\alpha = +1$ (red) and $W_\alpha = -1$ (blue).}
    \label{fig:snapshots_domain_coarsening}
\end{figure}

We consider the minimal short-range Kagome spin-ice Hamiltonian given in Eq.~(1) of the main text:
\begin{align}\label{eq:supp_spin_charge_H}
    \mathcal{H} = J \sum_{\langle i,j\rangle}\sigma_i \sigma_j + K \sum_{\langle \alpha,\beta\rangle} Q_\alpha Q_\beta,
\end{align}
where $\sigma_i = \pm 1$ denotes the Ising spin at site $i$ of the Kagome lattice, taking $\sigma_i = +1$ when pointing from its down-triangle into its up-triangle along the local easy axis. Here $J > 0$ is the nearest-neighbor (NN) antiferromagnetic spin-ice coupling within each corner-sharing triangle, and $K > 0$ is the NN repulsion between magnetic charges on adjacent triangles $\langle \alpha,\beta\rangle$~\cite{chern2011,chern2012,mizoguchi2017}.

Every Kagome site belongs to one up-triangle ($\triangle$, sublattice $A$ with $\eta_\alpha = +1$) and one down-triangle ($\triangledown$, sublattice $B$ with $\eta_\alpha = -1$), whose centers form a bipartite honeycomb lattice of $N_\triangle = 2L^2$ vertices connected by $N_s = 3L^2$ edges. Identifying each Kagome spin $\sigma_i$ with the dual honeycomb edge $\sigma_e$ and giving every edge the reference orientation from down-triangle to up-triangle, let $\mathcal{D}_{\alpha e}$ denote the oriented incidence matrix with entries $+1$ at $e$'s up-triangle endpoint, $-1$ at its down-triangle endpoint, and $0$ otherwise. The magnetic charge $Q_\alpha$ and staggered charge order parameter $W_\alpha$ then read
\begin{align}\label{eq:supp_Q_def}
    \bm{Q} = \mathcal{D}\bm{\sigma}, \qquad
    Q_\alpha = \eta_\alpha \sum_{e \ni \alpha} \sigma_e, \qquad
    W_\alpha = \eta_\alpha Q_\alpha = \sum_{e \ni \alpha} \sigma_e.
\end{align}
Thus $Q_\alpha = N_{\text{in}}(\alpha) - N_{\text{out}}(\alpha) \in \{\pm 1, \pm 3\}$ measures the net spin flux into triangle $\alpha$. On a periodic lattice, $\sum_\alpha \mathcal{D}_{\alpha e} = 0$ enforces global charge neutrality $\sum_\alpha Q_\alpha = 0$, whereas $W_\alpha$ is nonconserved under local spin flips. Squaring $Q_\alpha$ on a single triangle gives
\begin{align}\label{eq:Q_square_identity}
    Q_\alpha^2 = \left(\sum_{i \in \alpha} \sigma_i\right)^2 = 3 + 2 \sum_{\langle i,j\rangle \in \alpha} \sigma_i \sigma_j.
\end{align}
Because every NN Kagome bond belongs to a unique triangle, summing Eq.~\eqref{eq:Q_square_identity} over all triangles yields
\begin{align}\label{eq:NN_from_Q2}
    \sum_{\langle i,j\rangle} \sigma_i \sigma_j = \frac{1}{2} \sum_\alpha \left(Q_\alpha^2 - 3\right).
\end{align}

Substituting Eq.~\eqref{eq:NN_from_Q2} into Eq.~\eqref{eq:supp_spin_charge_H} reduces $\mathcal{H}$ directly to an exact function of $\bm{Q}$ alone~\cite{mizoguchi2017}:
\begin{align}\label{eq:supp_pure_charge_H}
    \mathcal{H}(\bm{Q}) &= \frac{J}{2} \sum_\alpha \left(Q_\alpha^2 - 3\right) + K \sum_{\langle \alpha,\beta\rangle} Q_\alpha Q_\beta \nonumber\\
    &= \frac{J - 3K}{2} \sum_\alpha Q_\alpha^2 + \frac{K}{2} \sum_{\langle \alpha,\beta\rangle} \left(Q_\alpha + Q_\beta\right)^2 - \frac{3}{2} J N_\triangle.
\end{align}
Every spin configuration in the charge fiber $\mathcal{F}_{\bm{Q}} = \{\bm{\sigma} : \mathcal{D}\bm{\sigma} = \bm{Q}\}$ therefore shares the identical energy $\mathcal{H}(\bm{Q})$. Writing $\Omega(\bm{Q}) = |\mathcal{F}_{\bm{Q}}|$ for the spin multiplicity of $\bm{Q}$, summing over $\mathcal{F}_{\bm{Q}}$ in thermal equilibrium at temperature $T$ ($k_B = 1$) gives the marginal charge weight $\Omega(\bm{Q})\exp[-\mathcal{H}(\bm{Q})/T]$.

For $0 < K < J/3$, both prefactors $(J - 3K)/2 > 0$ and $K/2 > 0$ in Eq.~\eqref{eq:supp_pure_charge_H} are positive, penalizing $|Q_\alpha| = 3$ monopole defects by at least $4(J - 3K)$ per defect and favoring staggered charge order ($Q_\alpha + Q_\beta = 0$, i.e., $W_\alpha = W_\beta = \pm 1$) as shown in Fig.~\ref{fig:snapshots_domain_coarsening}. Within the $|Q_\alpha| = 1$ ice manifold, Eq.~\eqref{eq:supp_pure_charge_H} simplifies to
\begin{align}\label{eq:H_ice_Ndw}
    \mathcal{H}_{\text{ice}}(\bm{Q}) = E_{\text{gs}} + 2K N_{\text{dw}}(\bm{Q}), \qquad
    N_{\text{dw}}(\bm{Q}) = \sum_{\langle \alpha,\beta\rangle} \frac{1 - W_\alpha W_\beta}{2},
\end{align}
where $E_{\text{gs}} = -\left(J + \frac{3}{2}K\right)N_\triangle$ is the ordered ground-state energy and $N_{\text{dw}}(\bm{Q})$ counts honeycomb bonds with $W_\alpha \neq W_\beta$ ($Q_\alpha = Q_\beta$), whose dual-lattice crossings form closed one-dimensional domain walls.

To connect Eq.~\eqref{eq:supp_spin_charge_H} with a purely spin-based Ising representation, consider any pair of adjacent triangles $\langle \alpha, \beta \rangle$ ($\eta_\alpha \eta_\beta = -1$) sharing site $i_0$, with spins $\{i_0, i_1, i_2\}$ on $\alpha$ and $\{i_0, j_1, j_2\}$ on $\beta$:
\begin{align}\label{eq:Q_alpha_Q_beta_expansion}
    -Q_\alpha Q_\beta = W_\alpha W_\beta
    = 1 + \sigma_{i_0}\left(\sigma_{i_1} + \sigma_{i_2} + \sigma_{j_1} + \sigma_{j_2}\right) + \left(\sigma_{i_1} + \sigma_{i_2}\right)\left(\sigma_{j_1} + \sigma_{j_2}\right),
\end{align}
where $\sigma_{i_0}(\sigma_{i_1}+\sigma_{i_2}+\sigma_{j_1}+\sigma_{j_2})$ comprises the four NN bonds incident on $i_0$, and $(\sigma_{i_1}+\sigma_{i_2})(\sigma_{j_1}+\sigma_{j_2})$ comprises the two second-neighbor bonds $\langle i,j\rangle_{\text{2nd}}$ and two inter-triangle third-neighbor bonds $\langle i,j\rangle_{\text{3rd}'}$ bridging $\alpha$ and $\beta$, excluding cross-hexagon diagonals. Summing Eq.~\eqref{eq:Q_alpha_Q_beta_expansion} over all $N_s$ shared vertices counts each $\langle i,j\rangle_{\text{2nd}}$ and $\langle i,j\rangle_{\text{3rd}'}$ bond once and each NN bond twice, rewriting Eq.~\eqref{eq:supp_spin_charge_H} as
\begin{align}\label{eq:supp_mapped_spin_H}
    \mathcal{H} = J_1 \sum_{\langle i,j\rangle}\sigma_i \sigma_j - K\sum_{\langle i,j\rangle_{\text{2nd}}} \sigma_i \sigma_j - K\sum_{\langle i,j\rangle_{\text{3rd}'}} \sigma_i \sigma_j - K N_s, \qquad J_1 = J - 2K,
\end{align}
which recovers the short-range Kagome Ising model of Ref.~\cite{mizoguchi2017} up to the constant $-K N_s$. In particular, our finite-temperature benchmark parameters $(J, K) = (1.2, 0.1)$ correspond to $J_1 = 1$ and $K = 0.1$, where the equilibrium charge-ordering transition occurs at $T_c \approx 0.163$~\cite{mizoguchi2017}.

\section{Domain Growth and Dynamic Scaling}\label{sec:domain_growth}

Domain coarsening is quantified via the equal-time connected correlation function of $W(\bm{r}_\alpha, t) = \eta_\alpha Q_\alpha(t)$,
\begin{align}
    C(\bm{r}, t) = \langle W(\bm{r}_0, t) W(\bm{r}_0 + \bm{r}, t) \rangle - \langle W(\bm{r}_0, t) \rangle \langle W(\bm{r}_0 + \bm{r}, t) \rangle,
\end{align}
averaged over reference sites $\bm{r}_0$ and independent quench trajectories, together with the staggered-charge structure factor
\begin{align}
    S(\bm{k}, t) = \sum_{\bm{r}} C(\bm{r}, t) e^{i\bm{k}\cdot\bm{r}}.
\end{align}
Along the principal Bravais lattice axes connecting same-sublattice triangles, $\eta(\bm{r}_0)\eta(\bm{r}_0 + \bm{r}) = +1$ gives $W(\bm{r}_0, t) W(\bm{r}_0 + \bm{r}, t) = Q(\bm{r}_0, t) Q(\bm{r}_0 + \bm{r}, t)$, while keeping $\eta_\alpha$ across both sublattices centers the staggered-order Bragg peak at $\bm{k} = \bm{0}$. Under dynamic scaling,
\begin{align}
    C(r, t) = \tilde{C}\!\left(\frac{r}{\ell(t)}\right), \qquad
    S(k, t) = \ell^2(t)\,\tilde{S}\!\left(k\ell(t)\right),
\end{align}
we extract the characteristic domain size $\ell(t)$ from $C(\ell(t), t) = C_0$ with $C_0 = 0.3$ via linear interpolation between adjacent lattice spacings, with statistical uncertainties obtained by standard error propagation from the ensemble standard errors across independent trajectories. For $L = 512$ at $C_0 = 0.3$, a power-law fit $\ell(t) = A t^\alpha$ over $10^2 \le t \le 1.5 \times 10^3$ gives $\alpha = 0.418(2)$, where the uncertainty reflects the sensitivity to the fitting window ($0.4165$--$0.4195$ across windows within $50 \le t \lesssim 2.2 \times 10^3$). Alternative choices, such as $C_0 = 0.2$ or $0.4$ ($\alpha \approx 0.414\text{--}0.423$) or azimuthally averaged correlations, yield consistent subdiffusive growth exponents well below $1/2$.

\begin{figure}[!htbp]
    \centering
    \includegraphics[width=0.47\linewidth]{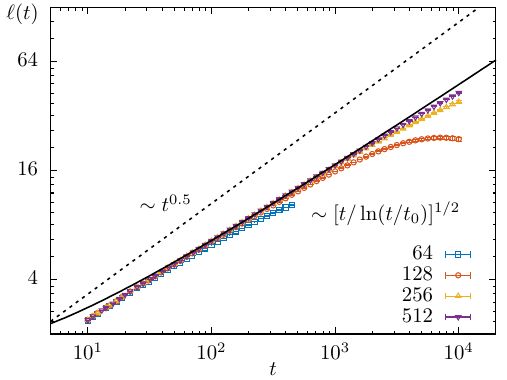}
    \caption{Logarithmic-growth test for the characteristic domain size $\ell(t)$ at $T = 0$ ($L = 64, 128, 256$, and $512$; same data as Fig.~1 of the main text). The solid curve shows a least-squares fit of $\ell_{\text{log}}(t) = B[t/\ln(t/t_0)]^{1/2}$ to the $L = 512$ data over $10^2 \le t \le 1.5 \times 10^3$, giving $B = 1.48(1)$ and $t_0 = 0.61(6)$; the dashed line indicates the Model~A slope $\sim t^{0.5}$.}
    \label{fig:supp_log_growth}
\end{figure}

A logarithmic correction to Allen-Cahn growth can produce an apparent exponent below $1/2$ over a finite time window~\cite{karsai2009}. For pure single-spin Glauber dynamics ($L = 512$), we therefore compare the power-law fit $\ell_{\text{pow}}(t) = A t^\alpha$ [Fig.~1 of the main text] with the logarithmically corrected form $\ell_{\text{log}}(t) = B[t/\ln(t/t_0)]^{1/2}$. Over $10^2 \le t \le 1.5 \times 10^3$, least-squares fits give $A = 0.954(2)$ and $\alpha = 0.418(2)$ for $\ell_{\text{pow}}(t)$, versus $B = 1.48(1)$ and $t_0 = 0.61(6)$ for $\ell_{\text{log}}(t)$ (Fig.~\ref{fig:supp_log_growth}). Although the two curves agree within $\sim 1.3\%$ inside this fitting window, the positive log-log curvature of $[t/\ln(t/t_0)]^{1/2}$ produces systematic upward deviations outside it at both early and late times (Fig.~\ref{fig:supp_log_growth}). More decisively, the logarithmic form predicts a monotonically increasing effective exponent $\alpha_{\text{eff}}^{\text{log}}(t) = d\ln\ell_{\text{log}}/d\ln t = \frac{1}{2}[1 - 1/\ln(t/t_0)]$, rising from $0.32$ to $0.43$ over $10 \le t \le 10^3$, in direct contrast to the measured $\alpha_{\text{eff}}(t)$ for $L = 512$ (inset of Fig.~1 of the main text), which relaxes downward from $\approx 0.46$ at early times onto a flat plateau around $0.418$.

\begin{figure}[!htbp]
    \centering
    \includegraphics[width=0.47\linewidth]{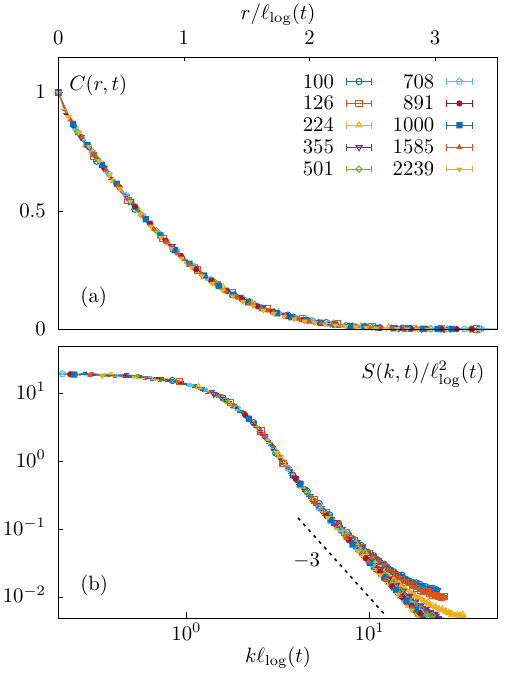}
    \caption{Dynamic scaling test at $T = 0$ ($L = 512$, same timestamps as Fig.~2 of the main text) using $\ell_{\text{log}}(t) = B[t/\ln(t/t_0)]^{1/2}$ with $B = 1.48(1)$ and $t_0 = 0.61(6)$ fixed from the fit in Fig.~\ref{fig:supp_log_growth} without parameter adjustment. (a) Equal-time staggered-charge correlation function $C(r,t)$ versus $r/\ell_{\text{log}}(t)$. (b) Rescaled structure factor $S(k,t)/\ell_{\text{log}}^2(t)$ versus $k\ell_{\text{log}}(t)$ on log-log scales, with the dashed line indicating the 2D Porod decay $k^{-3}$.}
    \label{fig:supp_log_collapse}
\end{figure}

Because $\ell_{\text{log}}(t)$ and $\ell_{\text{pow}}(t)$ remain within $\sim 2\%$ across the timestamps $10^2 \le t \lesssim 2.2 \times 10^3$ shown in Fig.~2 of the main text, rescaling $C(r,t)$ and $S(k,t)$ by $\ell_{\text{log}}(t)$ with no free parameters still yields a clean scaling collapse and $k^{-3}$ Porod tail (Fig.~\ref{fig:supp_log_collapse}). Nevertheless, the absence of upward log-log curvature and the downward relaxation of $\alpha_{\text{eff}}(t)$ onto a flat plateau support subdiffusive power-law growth $\ell(t) \sim t^{0.418}$ over the logarithmic form.

\FloatBarrier
\section{Microscopic Origin of Charge Memory}\label{sec:projection}

\subsection{Spin Dynamics and Zwanzig Projection}

Let $F_e\bm{\sigma}$ denote the spin state obtained by reversing $\sigma_e \to -\sigma_e$ on honeycomb edge $e = \langle\alpha,\beta\rangle$. By Eq.~\eqref{eq:supp_Q_def}, this flip shifts $Q_\alpha$ by $-2\eta_\alpha\sigma_e$ and $Q_\beta$ by $+2\eta_\alpha\sigma_e$, or equivalently shifts both staggered charges by $\Delta W_\alpha = \Delta W_\beta = -2\sigma_e$. Starting from the ice manifold ($|W_\alpha| = 1$ everywhere), any flip across a domain-wall bond ($W_\alpha = -W_\beta$) creates one $|Q| = 3$ defect at an energy cost $\Delta E_e \ge 4J - 12K = 4(J - 3K) > 0$. An ice-preserving charge exchange therefore requires equal endpoint staggered signs $W_\alpha = W_\beta \equiv W_e \in \{\pm 1\}$ and $\sigma_e = W_e$, meaning that $\sigma_e$ is a majority spin on both triangles; if $\sigma_e = -W_e$ (the shared minority dimer spin), reversing it creates two $|Q| = 3$ defects costing at least $8J - 16K = 8(J - 2K) > 0$.

For heat-bath Glauber dynamics~\cite{glauber_time-dependent_1963} with Poisson attempt rate $\nu_0$ per spin in continuous time ($\nu_0 = 1$ matching one sweep per $N_s$ attempts), the full single-spin rate is $w_e^{\text{full}}(\bm{\sigma}) = \nu_0 g_T(\Delta E_e(\bm{\sigma}))$, where
\begin{align}\label{eq:glauber_gT}
    g_T(\Delta E) = \frac{1}{1 + \exp(\Delta E/T)}, \qquad
    g_0(\Delta E) = \begin{cases}
        1, & \Delta E < 0, \\
        1/2, & \Delta E = 0, \\
        0, & \Delta E > 0.
    \end{cases}
\end{align}
At $T = 0$, once initial $|Q_\alpha| = 3$ defects annihilate ($t \lesssim 10$), transitions are restricted to candidate edges with $W_\alpha = W_\beta = W_e$, where the ice-manifold exchange rate separates into a charge-dependent energetic factor and a spin-dependent accessibility gate:
\begin{align}\label{eq:channel_factorization}
    a_e(\bm{\sigma}) = \frac{1 + W_e\sigma_e}{2} \in \{0, 1\}, \qquad
    w_e(\bm{\sigma}) = \nu_0 g_0\!\left(\Delta E_e[\bm{Q}]\right) a_e(\bm{\sigma}).
\end{align}
Under a hypothetical exchange $(W_\alpha, W_\beta) \to (-W_\alpha, -W_\beta)$, the shared bond $\langle\alpha,\beta\rangle$ preserves $W_\alpha W_\beta = +1$, while the four surrounding honeycomb bonds determine the energy change
\begin{align}\label{eq:outer_bond_dE}
    \Delta E_e[\bm{Q}] = 2K \left( W_\alpha \!\sum_{\alpha' \in \partial\alpha\setminus\{\beta\}}\! W_{\alpha'} + W_\beta \!\sum_{\beta' \in \partial\beta\setminus\{\alpha\}}\! W_{\beta'} \right) \in \{-8K, -4K, 0, 4K, 8K\}.
\end{align}
Inside a uniform staggered domain, all four outer neighbors match $W_e$, giving $\Delta E_e = +8K$ and $w_e = 0$: the bulk spin configuration is strictly frozen at $T = 0$. Accepted moves occur solely along domain walls ($\Delta E_e \le 0$), where each flip shifts the local minority-spin dimers, toggling adjacent boundary gates and, for $\Delta E_e = 0$ moves, leaving the flipped spin open ($a_e = 1$) for immediate zero-energy retraction ($g_0(0) = 1/2$). Moreover, because $a_e(\bm{\sigma})$ is linear in $\sigma_e$, spin correlations within a fixed charge sector $\mathcal{F}_{\bm{Q}}$ translate directly into spatial correlations of interfacial transition rates [with $g_e \equiv g_0(\Delta E_e[\bm{Q}])$]:
\begin{align}\label{eq:rate_covariance}
    \operatorname{Cov}(w_e, w_f \mid \bm{Q}) = \frac{1}{4}\nu_0^2 g_e g_f W_e W_f \operatorname{Cov}(\sigma_e, \sigma_f \mid \bm{Q}).
\end{align}

Let $\bm{p}(t)$ be the column vector of microscopic spin probabilities $p_{\bm{\sigma}}(t)$, evolving under the forward master equation
\begin{align}\label{eq:spin_master}
    \partial_t p_{\bm{\sigma}}(t) = \sum_e \left[ w_e^{\text{full}}(F_e\bm{\sigma}) p_{F_e\bm{\sigma}}(t) - w_e^{\text{full}}(\bm{\sigma}) p_{\bm{\sigma}}(t) \right], \qquad \partial_t \bm{p} = \mathsf{L}\bm{p}.
\end{align}
To obtain the exact evolution of the coarse-grained charge probabilities $P_{\bm{Q}}(t) = \sum_{\bm{\sigma} \in \mathcal{F}_{\bm{Q}}} p_{\bm{\sigma}}(t)$, define the charge-summation matrix $R_{\bm{Q}\bm{\sigma}} = \mathbf{1}[\bm{\sigma} \in \mathcal{F}_{\bm{Q}}]$ and the uniform lifting matrix $S_{\bm{\sigma}\bm{Q}} = \mathbf{1}[\bm{\sigma} \in \mathcal{F}_{\bm{Q}}]/\Omega(\bm{Q})$, which assigns equal weight to every spin state compatible with $\bm{Q}$. Since $RS = \mathsf{1}_Q$, the operator $\Pi = SR$ projects $\bm{p}(t)$ onto its fiber-uniform part $S\bm{P}(t)$, leaving a zero-sum conditional spin deviation $\bm{h}(t) \in \ker R$ that measures how far the hidden spin distribution inside each fiber departs from uniformity:
\begin{align}\label{eq:p_decomposition}
    \bm{P} = R\bm{p}, \qquad \bm{h} = (\mathsf{1} - \Pi)\bm{p}, \qquad \bm{p} = S\bm{P} + \bm{h}, \qquad R\bm{h} = \bm{0}.
\end{align}
Decomposing $\mathsf{L}$ into its four Zwanzig blocks
\begin{align}\label{eq:L_blocks}
    \mathsf{L}_{QQ} = R\mathsf{L}S, \qquad \mathsf{L}_{Qh} = R\mathsf{L}|_{\ker R}, \qquad
    \mathsf{L}_{hQ} = (\mathsf{1} - \Pi)\mathsf{L}S, \qquad \mathsf{L}_{hh} = (\mathsf{1} - \Pi)\mathsf{L}|_{\ker R}
\end{align}
rewrites Eq.~\eqref{eq:spin_master} as the coupled pair $\partial_t \bm{P} = \mathsf{L}_{QQ}\bm{P} + \mathsf{L}_{Qh}\bm{h}$ and $\partial_t \bm{h} = \mathsf{L}_{hQ}\bm{P} + \mathsf{L}_{hh}\bm{h}$. Integrating $\bm{h}(t)$ from any reference time $t_0$ and substituting back yields the exact generalized charge master equation~\cite{zwanzig1961}:
\begin{align}\label{eq:charge_gme}
    \partial_t \bm{P}(t) &= \mathsf{L}_{QQ} \bm{P}(t) + \int_{t_0}^t dt'\, \mathsf{M}_Q(t - t')\bm{P}(t') + \bm{I}_Q(t; t_0), \nonumber\\
    \mathsf{M}_Q(u) &= \mathsf{L}_{Qh} e^{\mathsf{L}_{hh}u}\mathsf{L}_{hQ}, \qquad \bm{I}_Q(t; t_0) = \mathsf{L}_{Qh} e^{\mathsf{L}_{hh}(t-t_0)}\bm{h}(t_0).
\end{align}
Each term has a direct physical meaning: $\mathsf{L}_{QQ}$ generates the naive Markovian charge evolution that would hold if spins re-equilibrated uniformly across $\mathcal{F}_{\bm{Q}}$ after every move; $\mathsf{L}_{hQ}$ records the non-uniform spin bias created by a charge transition; $e^{\mathsf{L}_{hh}u}$ evolves that hidden spin bias; and $\mathsf{L}_{Qh}$ feeds it back into subsequent charge transition rates. (Random-sequential Monte Carlo updates with one-attempt matrix $\mathsf{T} = \mathsf{1} + \mathsf{L}/(N_s\nu_0)$ obey the analogous discrete-step projection and converge to Eq.~\eqref{eq:charge_gme} in sweep time $t = n/N_s$.) For a $T = \infty$ random initial spin ensemble, $\bm{h}(0) = \bm{0}$, whereas by any waiting time $t_w > 0$ past interface motion builds up a history-dependent spin state
\begin{align}\label{eq:waiting_time_h}
    \bm{h}(t_w) = e^{\mathsf{L}_{hh}t_w}\bm{h}(0) + \int_0^{t_w} ds\, e^{\mathsf{L}_{hh}(t_w - s)}\mathsf{L}_{hQ}\bm{P}(s).
\end{align}
Because $a_e(\bm{\sigma})$ varies across $\mathcal{F}_{\bm{Q}}$, the aggregate transition rate from $\bm{\sigma} \in \mathcal{F}_{\bm{Q}}$ to neighboring charge sectors depends on the microscopic spin configuration ($\mathsf{L}_{Qh} \neq \mathsf{0}$). Exact elimination of the spins therefore yields a non-Markovian memory equation, whereas our honeycomb Kawasaki benchmark prescribes memoryless rates directly on $\bm{Q}$. Equation~\eqref{eq:charge_gme} establishes microscopically that ice-rule constraints generically generate non-Markovian spin memory in the charge sector. In Sec.~\ref{sec:hexagon}, we evaluate this kernel explicitly in an exactly solvable hexagonal sector, before extending the mechanism to the critical spin-liquid interior of growing 2D domains in Sec.~\ref{sec:collective}.

\subsection{Exact Solution for a Single Hexagon}\label{sec:hexagon}

To illustrate how degenerate spin cycles generate charge memory within the exact $T = 0$ dynamics, consider a single honeycomb hexagon with ring edge spins $x_j \in \{\pm 1\}$ ($j = 0, \dots, 5$, cyclic indices) whose six outward spoke spins are fixed to $+1$ and completed into a dimer covering of a uniformly ordered $W = -1$ exterior. At ring vertex $j$, Eq.~\eqref{eq:supp_Q_def} gives $W_j = 1 + x_{j-1} + x_j$. The two alternating ring states
\begin{align}\label{eq:hex_AB}
    A = (+, -, +, -, +, -), \qquad B = (-, +, -, +, -, +)
\end{align}
both give $W_j = +1$ at all six ring vertices inside the $W = -1$ background: they share the identical charge configuration $q_\circ$, closed six-spoke domain wall ($N_{\text{dw}} = 6$), and excitation energy $12K$ above the uniform $W = -1$ ground state ($x_j \equiv -1$), and are interchanged by one hexagonal loop flip.

\begin{table}[t]
\centering
\caption{Complete enumeration of ice-manifold spin states in the embedded six-edge hexagonal sector, corresponding to independent sets of the six-cycle ($x_{j-1}$ and $x_j$ never both $+1$), with energies measured relative to the uniformly ordered $W = -1$ background.}
\label{tab:hexagon_sector}
\begin{ruledtabular}
\begin{tabular}{lcc}
Positive ring-edge arrangement & Number of spin states & Energy above ordered state \\
\colrule
Zero positive edges ($x_j \equiv -1$) & 1 & $0$ \\
One positive edge & 6 & $8K$ \\
Two positive edges, cyclic separation two & 6 & $12K$ \\
Two positive edges, cyclic separation three (opposite) & 3 & $16K$ \\
Three alternating positive edges ($A$ and $B$) & 2 & $12K$ \\
\end{tabular}
\end{ruledtabular}
\end{table}

The ring satisfies the ice rule ($|W_j| = 1$) if and only if no two adjacent ring spins are both $+1$, giving the $18$ spin states listed in Table~\ref{tab:hexagon_sector}. Since $W_j = 1 + x_{j-1} + x_j$ implies $\Delta x_j = -\Delta x_{j-1}$ at fixed $W_j$, $A$ and $B$ are the only distinct spin states sharing the same charge configuration, mapping the $18$ spin states onto $17$ charge configurations. Under $T = 0$ single-spin Glauber dynamics, this 18-state sector is strictly closed throughout $0 < K < J/3$: any ice-preserving exchange in the exterior touches at most one ring vertex and costs $\Delta E \ge 4K > 0$, while creating $|Q| = 3$ defects costs at least $4(J - 3K) > 0$.

Flipping one majority ($+1$) ring spin in $A$ or $B$ produces six distinct $N_{\text{dw}} = 6$ charge states $q_j$ ($j = 0, \dots, 5$) via $\Delta E = 0$ moves of rate $w = \nu_0/2$ (and reverse rate $w$): $A$ connects exclusively to the three even-$j$ states, whereas $B$ connects exclusively to the three odd-$j$ states. Consequently, a trajectory returning to $q_\circ$ from an even neighbor $q_j$ lands deterministically in $A$ and can next exit only to even $q_k$ (rate $w$) and never to odd $q_k$ (rate $0$), even though a Markovian charge model would treat all six exits symmetrically. Writing $P_j$ for the probability of $q_j$, $P_\circ = p_A + p_B$, hidden spin imbalance $b = p_A - p_B$, and parity $\varepsilon_j = (-1)^j$, the exact master equation reads
\begin{align}\label{eq:hex_b_eq}
    \partial_t b = -3wb + w \sum_{j=0}^5 \varepsilon_j P_j, \qquad
    \partial_t P_j = (\mathsf{W}_0 \bm{P})_j + \frac{w}{2}\varepsilon_j b,
\end{align}
where $\mathsf{W}_0$ is the fiber-averaged Markovian charge generator (including $w P_\circ / 2 - 5w P_j$ on state $q_j$). Eliminating $b(t)$ yields an explicit rank-one $6 \times 6$ block in the charge memory kernel~\eqref{eq:charge_gme}:
\begin{align}\label{eq:hex_kernel}
    M_{jk}^{\text{hex}}(u) = \frac{w^2}{2}\varepsilon_j \varepsilon_k e^{-3wu}, \qquad
    I_j(u) = \frac{w}{2}\varepsilon_j e^{-3wu} b(t_0),
\end{align}
with $\sum_j \varepsilon_j = 0$ conserving probability. Note that every ring vertex borders one active ($+1$) and one blocked ($-1$) ring edge in both $A$ and $B$, so the instantaneous flip rate of each individual vertex charge $W_j$ is identical in $A$ and $B$; instead, $b = p_A - p_B$ biases which neighboring charge pairs exchange next, coupling the hidden spin state directly to domain-wall bond correlations.

Introducing charge-preserving hexagonal loop flips $A \leftrightarrow B$ at rate $r$ adds $-2rb$ to $\partial_t b$ in Eq.~\eqref{eq:hex_b_eq}, shortening the memory time to $\tau_{\text{hex}}(r) = (3w + 2r)^{-1}$ and suppressing both the kernel duration and its integrated weight:
\begin{align}\label{eq:hex_loop_kernel}
    M_{jk}^{\text{hex}}(u; r) = \frac{w^2}{2}\varepsilon_j \varepsilon_k e^{-(3w + 2r)u}, \qquad
    \int_0^\infty du\, M_{jk}^{\text{hex}}(u; r) = \frac{w^2 \varepsilon_j \varepsilon_k}{2(3w + 2r)}.
\end{align}
Extending this fixed-spoke ring to any even length $n \ge 6$ yields $F_{n-1} + F_{n+1}$ ice states ($F_n$ being Fibonacci numbers with $F_0 = 0, F_1 = 1$) and a unique alternating pair whose imbalance decays at rate $nw/2$, giving $M_{jk}^{(n)}(u) = \frac{w^2}{2}\varepsilon_j \varepsilon_k e^{-nwu/2}$. When every edge of the cycle sits directly on the active boundary, adding exit channels thus shortens the escape time $\tau_1 = 2/(nw)$ from a single alternating state. In a 2D coarsening domain, by contrast, extended cycles and strings reside mostly inside the frozen bulk ($\Delta E = +8K$) and intersect the active 1D boundary at only a small fraction of their links; reorganizing an extended constraint pattern of span $R$ therefore requires progressive multi-step boundary propagation across distance $\sim R$, causing the effective memory time to grow with scale. Thus, whereas local ice-rule spin memory has a bounded lifetime in isolated finite clusters, embedding it inside the critical dimer-covering spin liquid of growing 2D domains elevates it into scale-dependent spin-liquid memory.

\section{Collective Interface Memory}\label{sec:collective}

\subsection{Spin Loops and Strings}\label{sec:loops_strings}

To characterize the extended spin structures hosted inside growing 2D domains, note that any two spin configurations $\bm{\sigma}, \tilde{\bm{\sigma}} \in \mathcal{F}_{\bm{Q}}$ sharing the full charge vector obey
\begin{align}\label{eq:equal_charge_cycle}
    \mathcal{D}(\tilde{\bm{\sigma}} - \bm{\sigma}) = \bm{0}.
\end{align}
At each trivalent honeycomb vertex, reversed edges contribute $\pm 2$; vanishing sum implies that either zero or two incident edges change with opposite signs. Every occupied vertex of the difference graph thus has degree two, decomposing $\tilde{\bm{\sigma}} - \bm{\sigma}$ uniquely into vertex-disjoint closed cycles (including possible winding cycles on a torus) along which $\bm{\sigma}$ alternates in sign. Equivalently, orienting each edge along its actual spin direction ($\triangledown \to \triangle$ for $\sigma_e = +1$ and $\triangle \to \triangledown$ for $\sigma_e = -1$) identifies charge-preserving alternating cycles with directed simple cycles. Reversing all spins on any such cycle $\mathcal{C}$ preserves $\bm{Q}$ and $\mathcal{H}(\bm{Q})$ across arbitrary domain geometries while toggling the accessibility gate and rate on every candidate edge $e \in \mathcal{C}$:
\begin{align}\label{eq:cycle_rate_toggle}
    \Delta_{\mathcal{C}} a_e = -W_e \sigma_e, \qquad
    \Delta_{\mathcal{C}} w_e = -\nu_0 g_e W_e \sigma_e,
\end{align}
leaving all edges outside $\mathcal{C}$ unchanged.

Within an ordered domain of staggered sign $W \in \{\pm 1\}$, each vertex has one minority spin and two majority spins, defining the dimer occupation $n_e$ and majority-spin indicator $u_e$:
\begin{align}\label{eq:dimer_complement}
    n_e = \frac{1 - W\sigma_e}{2}, \qquad u_e = 1 - n_e = \frac{1 + W\sigma_e}{2}.
\end{align}
The $n_e = 1$ edges form a honeycomb dimer covering, while the $u_e = 1$ edges have degree two inside the domain and form self-avoiding \textit{dimer-complement loops} (with fractal dimension $D_f = 7/4$ in the uniform fully packed loop ensemble~\cite{kondev1996,jaubert2011}) or open \textit{majority-spin strings} terminating at bounding domain walls where $W_\alpha \neq W_\beta$. On candidate edges, $u_e = a_e$ directly marks unblocked majority-spin channels, whereas a sign-alternating cycle $\mathcal{C}$ alternates between $n_e = 1$ and $u_e = 1$ edges, preserving all charges upon reversal while reconnecting the majority-spin network.

\subsection{Interface Dynamics and Growth Laws}\label{sec:interface_dynamics}

Within the defect-free ice sector, specifying all closed domain boundaries together with the staggered domain signs defines a marked interface configuration $\Sigma$ that uniquely determines $\bm{Q}$, so relabeling $\bm{Q} \to \Sigma$ in Eq.~\eqref{eq:charge_gme} remains exact. To obtain a coarse-grained continuum description of a thin domain wall with slowly varying curvature $\kappa$ and line stiffness $\gamma$, we linearize the coupling between the normal interface velocity $v_n(t)$ (driven by the thermodynamic curvature force $-\gamma\kappa$~\cite{allen1979,bray1994a}) and slow interface-coupled spin-background modes $\bm{b}(t)$:
\begin{align}\label{eq:thin_wall_linear}
    \zeta_0 v_n(t) = -\gamma\kappa(t) - \mathsf{K}_{vb}(t)\bm{b}(t) + \xi_0(t), \qquad
    \partial_t \bm{b}(t) = -\mathsf{R}_b(t)\bm{b}(t) + \mathsf{K}_{bv}(t)v_n(t) + \bm{\xi}_b(t),
\end{align}
where $\zeta_0$ is the bare local friction, $\mathsf{R}_b$ governs background relaxation, $\mathsf{K}_{bv}$ and $\mathsf{K}_{vb}$ couple interface motion to $\bm{b}$, and $\xi_0, \bm{\xi}_b$ denote coarse-grained fluctuations. Defining the background propagator $U_\Sigma(t, t')$ by $\partial_t U_\Sigma(t, t') = -\mathsf{R}_b(t) U_\Sigma(t, t')$ with $U_\Sigma(t', t') = \mathsf{1}$ and eliminating $\bm{b}(t)$ yields the nonlocal Allen-Cahn curvature-flow equation
\begin{align}\label{eq:nonlocal_allen_cahn}
    \zeta_0 v_n(t) + \int_{t_0}^t dt'\, \mathsf{\Gamma}_\Sigma(t, t') v_n(t') = -\gamma\kappa(t) + \eta_\Sigma(t; t_0), \qquad
    \mathsf{\Gamma}_\Sigma(t, t') = \mathsf{K}_{vb}(t) U_\Sigma(t, t') \mathsf{K}_{bv}(t'),
\end{align}
where $\eta_\Sigma(t; t_0) = \xi_0(t) - \mathsf{K}_{vb}(t)U_\Sigma(t, t_0)\bm{b}(t_0) - \mathsf{K}_{vb}(t)\int_{t_0}^t dt'\, U_\Sigma(t, t')\bm{\xi}_b(t')$ combines the effective noise and initial-memory terms.

At $T = 0$, because a charge-ordered domain interior is reorganized solely through interface passage, erasing an extended spin cycle or majority-spin string of spatial span $R$ (lattice spacing $a$) and contour length $s(R)$ requires multi-step boundary motion, analogous to trail-rearrangement kinetics of defects in constrained lattices~\cite{rakala2021,chakraborty2026,pei2026,husterzapke2025}. Directed rewriting by advancing fronts scales with $s(R)$, diffusive backtracking along the contour scales with $s^2(R)$, and multiple boundary contacts dress these processes, motivating a scale-dependent reorganization lifetime $\tau(R) = \tau_0 (R/a)^{z_b}$ with $z_b > 0$~\cite{henley1997}. Local modes with bounded lifetimes merely renormalize $\zeta_0$; anomalous coarsening emerges when the active span cutoff grows with the domain size $\ell(t)$.

In a locally quasi-stationary window, decomposing the dissipative interface drag into background modes of span $R \in [a, R_c]$ with spectral weight $\rho_\Sigma(R) = \Gamma_0 (R/a)^{-\chi}$ ($\chi > 0$) per logarithmic scale interval gives the memory kernel
\begin{align}\label{eq:scale_resolved_Gamma}
    \Gamma(u; R_c) = \int_a^{R_c} \frac{dR}{R}\, \rho_\Sigma(R) e^{-u/\tau(R)}
    = \frac{\Gamma_0}{z_b} (u/\tau_0)^{-\mu} \int_{u/\tau_c}^{u/\tau_0} dy\, y^{\mu - 1} e^{-y},
\end{align}
where $\mu = \chi / z_b$ and $\tau_c = \tau_0 (R_c/a)^{z_b}$. For $\tau_0 \ll u \ll \tau_c$, the kernel decays algebraically as $\Gamma(u; R_c) \propto u^{-\mu}$, while its time integral defines the scale-dependent excess friction
\begin{align}\label{eq:excess_friction}
    \Delta\zeta(R_c) = \int_0^\infty du\, \Gamma(u; R_c) = \Gamma_0 \tau_0 \begin{cases}
        \dfrac{(R_c/a)^{z_b - \chi} - 1}{z_b - \chi}, & z_b \neq \chi, \\[8pt]
        \ln(R_c/a), & z_b = \chi.
    \end{cases}
\end{align}
Because each defect-free domain maps onto the critical honeycomb dimer liquid~\cite{moessner2003,kenyon2008,henley2010}, interface-coupled spin structures extend up to a cutoff $R_c \sim \ell(t)$ set by the domain size.

For a normal interface height mode $u_q(t)$ of wavevector $q$, Eq.~\eqref{eq:nonlocal_allen_cahn} takes the form $\zeta_0 \partial_t u_q + \int_0^t dt'\, \Gamma(q, t - t')\partial_{t'} u_q = -\gamma q^2 u_q + \eta_q$, with Laplace response denominator $\gamma q^2 + p[\zeta_0 + \tilde{\Gamma}(q, p)]$, where $\tilde{\Gamma}(q, p) = \int_0^\infty du\, e^{-pu}\Gamma(q, u)$. Under single-length scaling ($q \sim \ell^{-1}$, $p \sim t^{-1}$), balancing curvature restoration against memory-dressed damping gives~\cite{bray1994a}
\begin{align}\label{eq:laplace_growth_closure}
    \ell^2(t) \sim \frac{\gamma t}{\zeta_0 + \tilde{\Gamma}\!\left(\ell^{-1}(t), t^{-1}\right)}.
\end{align}
Three coarsening regimes follow from Eqs.~\eqref{eq:excess_friction} and \eqref{eq:laplace_growth_closure}. When $z_b < \chi$ ($\mu > 1$), $\Delta\zeta(R_c)$ saturates as $\ell(t)$ grows, leaving a finite low-frequency friction $\tilde{\Gamma}(0, 0) < \infty$ and preserving the standard Allen-Cahn law $\ell(t) \sim t^{1/2}$. At the special marginal boundary $z_b = \chi$ ($\mu = 1$), the scale dependencies of the spectral weight and relaxation time cancel exactly so that each logarithmic scale interval contributes equally to the effective friction; then $\Gamma(u) \sim u^{-1}$ gives $\tilde{\Gamma}(p) \sim \ln[1/(p\tau_0)]$ and $\Delta\zeta(\ell) \sim \ln(\ell/a)$, yielding the logarithmically corrected Allen-Cahn law tested in Sec.~\ref{sec:domain_growth},
\begin{align}\label{eq:log_growth_law}
    \ell(t) \sim \left[\frac{t}{\ln(t/\tau_0)}\right]^{1/2}.
\end{align}
Because the present theory provides no mechanism enforcing the exact equality $z_b = \chi$, this logarithmic behavior represents a special marginal case rather than a generic regime. By contrast, throughout the extended regime $z_b > \chi$ ($0 < \mu < 1$), the excess friction diverges algebraically with scale. Over times $\tau_0 \ll t \ll \tau_c$, the algebraic tail $\Gamma(u) \sim u^{-\mu}$ gives $\tilde{\Gamma}(p) \sim p^{\mu - 1} \gg \zeta_0$, yielding subdiffusive power-law coarsening,
\begin{align}\label{eq:power_law_mu}
    \ell(t) \sim t^{\alpha}, \qquad \alpha = \frac{\mu}{2} < \frac{1}{2},
\end{align}
while in the opposite limit $\tau_c(\ell) \ll t$, the diverging quasi-static friction $\Delta\zeta(\ell) \sim \ell^{z_b - \chi}$ in $\dot{\ell} \sim \gamma/[\ell\Delta\zeta(\ell)]$ similarly yields a reduced power law $\ell(t) \sim t^{1/(2 + z_b - \chi)}$.

\section{Loop Updates and Charge-Only Dynamics}

To relax the spin-liquid background without altering the charges, we interleave the $N_s = 3L^2$ single-spin Glauber attempts per sweep with $O(L^2)$ charge-preserving hexagonal loop attempts. In each attempt, one of the $L^2$ elementary hexagons is chosen uniformly at random; if its six perimeter spins alternate in sign, all six are flipped simultaneously with probability $1$ (leaving every $Q_\alpha$ and $\mathcal{H}(\bm{Q})$ unchanged), while non-alternating hexagons are left unchanged. This provides a bulk relaxation channel inside ordered domains at an effective rate $r > 0$ per hexagon, modifying mode decay rates to $\tau^{-1}(R; r) \simeq \tau_{\text{wall}}^{-1}(R) + r\lambda_{\text{loop}}(R)$ [generalizing Eq.~\eqref{eq:hex_loop_kernel}]. Whenever this bulk relaxation decays more slowly with scale than the spectral weight, $\lambda_{\text{loop}}(R) \sim R^{-z_{\text{loop}}}$ with $z_{\text{loop}} < \chi$ (e.g., $\chi > 2$ for diffusive height relaxation with $z_{\text{loop}} = 2$), a finite $r > 0$ cuts off the long-memory tail of contractible spin modes, keeps $\tilde{\Gamma}(\ell^{-1}, t^{-1})$ finite at late times, and restores $\alpha = 1/2$.

In the spin-free Markovian reference model [Fig.~3(c) of the main text], Ising charges $Q_\alpha = \pm 1$ on the $N_\triangle = 2L^2$ honeycomb vertices evolve directly under
\begin{align}
    \mathcal{H}_{\text{eff}} = K \sum_{\langle \alpha, \beta \rangle} Q_\alpha Q_\beta
\end{align}
via zero-temperature nearest-neighbor Kawasaki exchange with no spin constraints ($a_e \equiv 1$). For a randomly selected honeycomb bond $e = \langle \alpha, \beta \rangle$, if $Q_\alpha = Q_\beta$, the move is rejected, whereas if $Q_\alpha = -Q_\beta$ ($W_\alpha = W_\beta$), exchanging $(Q_\alpha, Q_\beta) \to (-Q_\alpha, -Q_\beta)$ changes the energy by $\Delta E_e = -2K ( Q_\alpha \sum_{\alpha' \in \partial\alpha \setminus \{\beta\}} Q_{\alpha'} + Q_\beta \sum_{\beta' \in \partial\beta \setminus \{\alpha\}} Q_{\beta'} )$ [equivalent to Eq.~\eqref{eq:outer_bond_dE}] and is accepted with the zero-temperature Glauber probability $g_0(\Delta E_e)$ of Eq.~\eqref{eq:glauber_gT} ($1$ for $\Delta E_e < 0$, $1/2$ for $\Delta E_e = 0$, $0$ for $\Delta E_e > 0$). Although global charge $\sum_\alpha Q_\alpha = 0$ is conserved, the staggered order parameter $W_\alpha = \eta_\alpha Q_\alpha$ is nonconserved under nearest-neighbor exchange, placing $\mathcal{H}_{\text{eff}}$ in the Model~A universality class with asymptotic $\alpha = 1/2$~\cite{fogedby1988,das2017}. Over the simulated window ($L = 256$), $\mathcal{H}_{\text{eff}}$ and loop-updated Kagome spin ice follow parallel power laws with overlapping $\alpha_{\text{eff}}(t) \approx 0.483$ [Fig.~3(c) and inset of the main text], confirming that local hexagonal loop updates effectively relax the conditional spin memory.

Finally, because $\mathsf{\Gamma}_\Sigma$ renormalizes the temporal response to curvature without altering the equal-time $\mathbb{Z}_2$ domain geometry, persistent charge clusters still scale with domain size as $P(t) \sim [\ell(t)]^{-(d - d_f)}$~\cite{manoj_scaling_2000,blanchard2014,christiansen2021}, consistent with the near-collapse in the inset of Fig.~4 of the main text; spin-liquid memory therefore reduces $\alpha$ and $\theta = (d - d_f)\alpha$ proportionally while leaving $d_f$ nearly unchanged.

\section{Finite-Temperature Coarsening}

At finite temperature $T > 0$, replacing $\mathsf{L}$ by the thermal generator $\mathsf{L}^{(T)}$ in Eq.~\eqref{eq:charge_gme} preserves the exact projected memory kernel $\mathsf{M}_Q(u; T) = \mathsf{L}_{Qh}^{(T)} e^{\mathsf{L}_{hh}^{(T)} u}\mathsf{L}_{hQ}^{(T)}$ while opening thermally activated pathways that relax spin-manifold memory. By Eq.~\eqref{eq:outer_bond_dE}, uphill ice-preserving charge exchanges cost at least $\Delta E = 4K = 0.4$ along domain walls and $8K = 0.8$ in the bulk, whereas $|Q_\alpha| = 3$ monopole defects cost at least $4(J - 3K) = 3.6 \gg T_c \approx 0.163$ (for $J = 1.2$, $K = 0.1$)~\cite{mizoguchi2017} and remain exponentially suppressed throughout the ordered phase. Activated background rearrangements over a barrier $\Delta_b \ge 4K$ therefore acquire an Arrhenius lifetime
\begin{align}\label{eq:thermal_cutoff}
    \tau_b(T) \simeq \tau_b^{(0)} e^{\Delta_b / T}, \qquad
    T_\times \simeq \frac{\Delta_b}{\ln\!\left[t_{\text{obs}} / \tau_b^{(0)}\right]},
\end{align}
cutting off the slow-mode memory propagator as $\exp[-(t - t')/\tau_b(T)]$ and defining a dynamical crossover scale $T_\times$ over a finite observation window $t_{\text{obs}}$, distinct from the equilibrium transition $T_c$.

\begin{figure}[!htbp]
    \centering
    \includegraphics[width=0.47\linewidth]{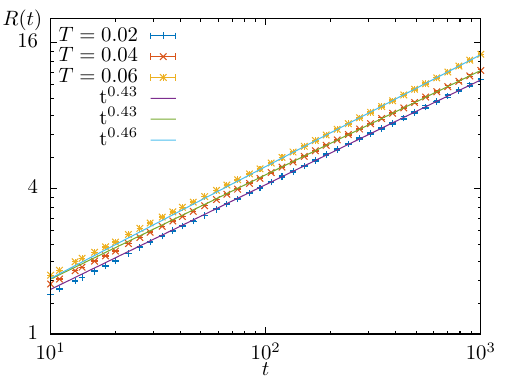}
    \caption{Characteristic domain size $\ell(t)$ [labeled $R(t)$ on the vertical axis] versus time for quenches from $T = \infty$ to finite temperatures $T = 0.02, 0.04$, and $0.06$ below the charge-ordering transition $T_c \approx 0.163$ ($J = 1.2$, $K = 0.1$). Power-law fits yield effective exponents $\alpha(T) \approx 0.43\text{--}0.46$, remaining below the Model~A value $\alpha = 0.5$.}
    \label{fig:supp_finite_T}
\end{figure}

As shown in Fig.~\ref{fig:supp_finite_T}, for subcritical quenches to $T = 0.02, 0.04$, and $0.06$, $\ell(t)$ still follows subdiffusive growth $\ell(t) \sim t^{\alpha(T)}$ with $\alpha(T) \approx 0.43\text{--}0.46 < 0.5$ over $t_{\text{obs}} = 10^3$. At $T = 0.02$ and $0.04$, $\tau_b(T) \gg t_{\text{obs}}$, keeping $\alpha(T) \approx 0.43$ close to its $T = 0$ value; by $T = 0.06 \sim T_\times$ (for $\Delta_b = 4K$ and $\tau_b^{(0)} \sim 1$), thermally activated $\Delta E = 4K$ moves begin to relax blocked boundary spins within the observation window, raising the effective exponent to $\alpha \approx 0.46$ while retaining clear memory suppression below $0.5$.

\begin{figure}[!htbp]
    \centering
    \includegraphics[width=0.47\linewidth]{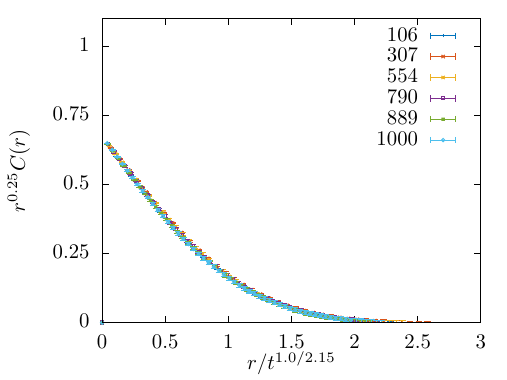}
    \caption{Dynamic scaling collapse of the rescaled equal-time staggered-charge correlation function $r^{\eta} C(r,t)$ (with the 2D Ising critical anomalous dimension $\eta = 1/4$) versus $r/t^{1/z}$ ($z \approx 2.15$) at times $t = 106\text{--}1000$ following a quench to the critical point $T_c \approx 0.163$ ($J = 1.2$, $K = 0.1$).}
    \label{fig:critical_point_cr_collapsing}
\end{figure}

Finally, for a quench directly to the equilibrium critical point $T_c \approx 0.163$ (Fig.~\ref{fig:critical_point_cr_collapsing}), thermal charge fluctuations proliferate within the ice manifold and $r^{\eta} C(r,t)$ with $\eta = 1/4$ collapses cleanly against $r/t^{1/z}$ with $z \approx 2.15$~\cite{humayun1991}, confirming equilibrium 2D Ising dynamic criticality at the transition.

\FloatBarrier
\bibliography{spin_ice_coarsening_dynamics}